# Electrical Breakdown in Nonuniform Air Gaps Under Repetitive Fast-Rise Pulses: A Review of Reduced-Pressure Evidence for Electric Aircraft

Babak Porkar and Mona Ghassemi
Department of Electrical and Computer Engineering
The University of Texas at Dallas, Richardson, TX, USA

**Abstract—Air clearances in wide-body all-electric aircraft can combine strongly nonuniform electric fields, absolute pressures from approximately 100 kPa down to 18.8 kPa, and repetitive, high-slew-rate bipolar square waves at tens to hundreds of kilohertz. This review compares DC, sinusoidal, impulse, and repetitive-pulse studies and distinguishes complete breakdown from corona inception and streamer propagation. The atmospheric square-wave data show that the measured frequency dependence of breakdown voltage varies with rise time. Reduced-pressure AC, DC, and single-impulse tests provide reference data for specific electrode geometries and waveforms. The reviewed literature provides neither complete-breakdown measurements nor a validated predictive model for the combined aircraft conditions. Research priorities include measuring the probability of first breakdown at specified pulse exposures, isolating the effects of rise time, voltage dwell, and interpulse interval, and validating models against time-resolved discharge measurements and breakdown statistics.**

## I. Introduction

For decades, Paschen's law has provided a baseline for estimating the breakdown voltage of uniform air gaps under quasi-static conditions. For air at 20 °C, the Paschen-type relation $\widehat{U}_b = 6.72\sqrt{pd} + 24.36\,pd$ gives the peak breakdown voltage $\widehat{U}_b$ in kilovolts, where $p$ is the absolute pressure in bar and $d$ is the electrode separation in centimeters [1]. At a specified pressure, this relation can be inverted to estimate the gap distance corresponding to a target breakdown voltage.

For future wide-body all-electric aircraft, kilovolt-class power distribution is being considered to limit current and meet system mass constraints. However, higher voltages and the drive to minimize equipment size increase electric field strengths. Another emerging trend is the adoption of converters based on wide-bandgap (WBG) devices, which can subject air clearances in power converters, motor terminal boxes, cable terminations, and connectors to high-frequency, high-slew-rate voltage pulses [2, 3]. The electric fields across these clearances are often strongly nonuniform. In unpressurized areas of wide-body aircraft, these millimeter- to centimeter-scale air gaps can be exposed to ambient pressures ranging from 101.3 kPa at sea level to approximately 18.8 kPa at 40,000 ft.

For air gaps in this size range, most studies have examined field nonuniformity, repetitive voltage pulsing, and reduced pressure individually or in pairs. Data on complete breakdown under the combined influence of all three conditions remain scarce. This review synthesizes the available measurements and models to assess their applicability to aircraft clearance design and identify the experiments needed to close that gap.

## II. Breakdown in Strongly Nonuniform Air Gaps Under DC, AC (50/60 Hz), and Standard Lightning and Switching Impulses

Breakdown in strongly nonuniform air gaps with millimeter- to centimeter-scale electrode separations has long been investigated under positive and negative DC, power-frequency AC (50/60 Hz), and standard lightning and switching impulses. Classical results are documented in textbooks such as [1]. However, predicting complete breakdown in strongly nonuniform air gaps remains an open problem. For example, no general formula predicts the breakdown voltage of needle–plane air gaps across electrode geometries and voltage waveforms. The classical streamer criterion describes the avalanche-to-streamer transition [1], however complete breakdown additionally requires a conducting path to form across the gap. Recent experimental and modeling studies continue to refine our understanding of how electrode geometry and applied voltage govern breakdown in strongly nonuniform air gaps.

For example, in atmospheric-pressure DC tests on 1–14 mm needle–plate gaps, a negative needle generally required a smaller voltage magnitude for breakdown at gap lengths below about 5 mm, while a positive needle required a smaller magnitude at longer gaps [4].

In the theoretical side, recent work has developed gas-discharge plasma models [5] and examined how the overall cathode profile affects negative corona and Trichel pulses [6], [7]. These simulations capture the complex discharge dynamics associated with electrode shape, but stop short of modeling complete gap breakdown. Extending them to capture the transition to a spark may require coupling the plasma transport equations to a gas-energy equation so that discharge-induced heating and the resulting changes in gas density are accounted for during the formation of a conducting channel across the gap.

## III. Air Breakdown under High-Frequency Voltages

Air breakdown under high-frequency voltages has been studied in a range of applications, with experiments spanning uniform and strongly nonuniform electric fields and using both sinusoidal and pulsed excitation. Few studies address the combination of conditions relevant to the aircraft clearances considered here: strongly nonuniform fields and repetitive, high-slew-rate square-wave voltages at high switching frequencies. The available breakdown measurements apply to specific electrode geometries and test conditions, while the analytical treatments primarily describe discharge inception or early propagation. To the best of our knowledge, no general relation predicts the voltage required for complete gap breakdown under these combined conditions. This section reviews selected studies and assesses what their results can tell us about aircraft air clearances.

### *A. Strongly nonuniform air gaps under high-frequency, fast-rise bipolar square waves*

To the best of our knowledge, [8] is the only published study that reports complete breakdown measurements in a strongly nonuniform air gap under bipolar square-wave excitation while varying both repetition frequency and rise time. The tests used a 0.5 mm needle–plane air gap at atmospheric pressure, with frequencies of 2.5–75 kHz and rise times of 50–150 ns. The voltage was increased until complete breakdown, with five trials per setting. At a rise time of 125 ns, the mean breakdown voltage decreased from 4.680 kV at 20 kHz to 3.000 kV at 75 kHz. The other rise times showed no consistent decline over this frequency interval. At each of the eight tested frequencies, increasing the rise time from 50 to 75 ns increased the mean breakdown voltage. The highest mean occurred at 125 ns for six frequencies and at 100 ns for the remaining two. For the tested gap, these results show that the measured effect of frequency depended on rise time and that the rise time yielding the highest mean breakdown voltage depended on frequency.

### *B. Weakly nonuniform and strongly nonuniform air gaps and high frequency sinusoidal excitation*

As noted in Section III.A, published measurements of complete breakdown in strongly nonuniform air gaps under high-frequency, fast-rise bipolar square-wave excitation are scarce. The applicability of sinusoidal breakdown measurements to fast-rise bipolar square waves requires validation under the relevant waveform. This subsection therefore presents two illustrative studies: Müller’s early megahertz measurements in sphere–sphere gaps and Luo et al.’s recent kilohertz measurements in point–plane gaps. In 1934, Müller measured the breakdown voltage of atmospheric-pressure air between 10 mm diameter spherical electrodes, resulting in weakly uniform electric field, at 50 Hz and at frequencies from 0.88 to 25 MHz [9]. As shown in Fig. 1, the frequency dependence was nonmonotonic. At a gap length of approximately 4 mm, the breakdown voltage was lower at 2.5 and 3.3 MHz than at 50 Hz. It increased again at 12 and 25 MHz, with the 25 MHz value approaching the 50 Hz value. The separation between the curves was more pronounced at larger gaps.

More recently, Luo et al. measured breakdown in 2.5–10 mm point–plane air gaps at atmospheric pressure under sinusoidal excitation from 50 Hz to 5 kHz [10]. The mean breakdown voltage at 5 kHz exceeded the corresponding 50 Hz value for all four point–plane gaps. The increases were approximately 10%, 29%, 54%, and 45% for gap lengths of 2.5, 5, 7.5, and 10 mm, respectively, with the largest relative increase at 7.5 mm [10].

The increase observed in the kilohertz point–plane tests and the nonmonotonic response observed in the megahertz sphere-gap tests illustrate the importance of specifying the electrode geometry, gap length, and frequency range when reporting frequency effects. Applying these trends to insulation clearances subjected to fast-rise bipolar square waves from present-day WBG-based converters requires validation under the relevant voltage waveforms and repetition rates, typically ranging from tens to hundreds of kilohertz.

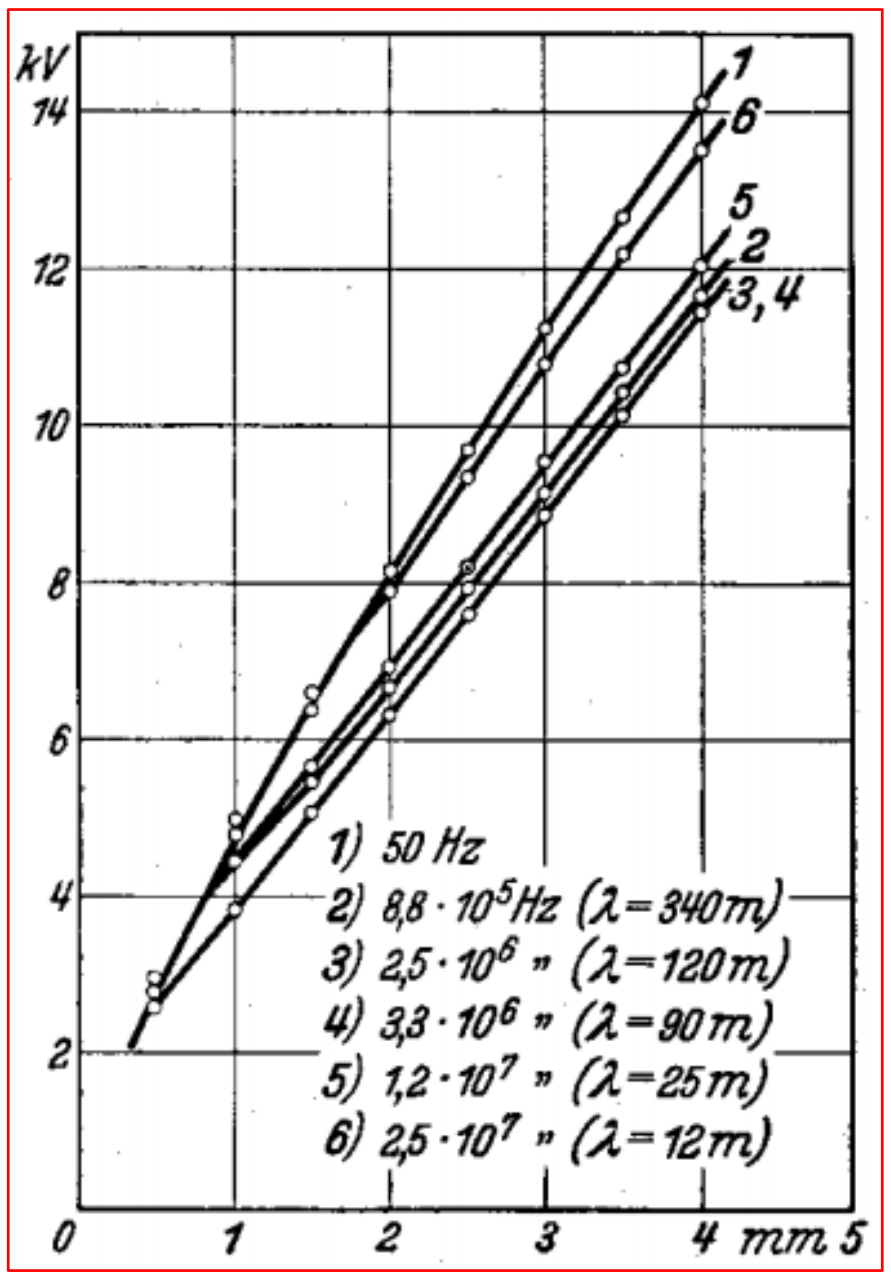

**Fig. 1.** Breakdown voltage versus gap length for 10 mm diameter spherical electrodes in atmospheric-pressure air under sinusoidal excitation at 50 Hz, 0.88 MHz, 2.5 MHz, 3.3 MHz, 12 MHz, and 25 MHz [9].

### *C. Uniform air gap and short nanosecond pulses and pulse trains*

Repetitive pulses with a rise time of approximately 10 ns and a width of 20–30 ns at half peak were applied across a dry-air gap between parallel-plane electrodes [11]. For a 5 mm gap at a nominal 100 kV, a single pulse produced breakdown at 100 and 200 kPa. At the higher pressures tested in this comparison, breakdown required repeated pulses [11]. At fixed pressure, increasing the repetition rate shortened the elapsed stressing time but increased the number of applied pulses to breakdown in those tests. The distinction is important because the same number of pulses occupies less time at higher repetition rate. A shorter elapsed time alone cannot establish that each successive pulse has a higher probability of producing breakdown.

### *D. Weakly nonuniform and Strongly nonuniform air gaps and short nanosecond pulses and pulse trains*

Point–plane tests at atmospheric pressure with similarly short pulses showed only a weak dependence of breakdown on voltage polarity under the conditions investigated [12]. The authors proposed that residual ions and excited species contributed to the observed behavior. Pulse-count and delay measurements show that a given train can lead to a different outcome from an isolated pulse. Identifying the responsible species would require independent diagnostics. For insulation evaluation the relevant endpoint is the first complete breakdown, with prior corona or other sub-breakdown activity recorded where detectable.

Bursts of same-polarity nanosecond impulses to an asymmetric brass tip–plane gap were applied in [13]. The tapered electrode was 40 mm long and 20 mm in body diameter, with a 2 mm tip diameter. The plane was approximately 60 mm in diameter. The generator delivered negative pulses with a nominal peak magnitude of 80 kV, a rise time of approximately 10 ns, and a full width at half maximum of 20–30 ns. The tip and plane were interchanged to test both relative polarities in separate runs. Over 10–1000 Hz, increasing the repetition rate shortened both the delay within the breakdown pulse and the elapsed stressing time from the first pulse to breakdown.

At atmospheric pressure, positive 37.5 kV pulses with a rise time of approximately 25 ns and a full width at half maximum of 40 ns were applied between a 12 mm diameter copper tube anode and a copper-grid cathode [14]. Over 100–1000 Hz, the discharge remained diffuse across a 25 mm gap. At 20 mm, it remained diffuse through 500 Hz, while filaments appeared alongside the diffuse discharge at 750 and 1000 Hz. The 1 s exposures show that gap spacing and repetition rate influenced discharge morphology at a fixed peak voltage. The images document a change in discharge mode and provide no breakdown-voltage threshold.

Pulses with nominal durations of 10 and 50 ns were compared in synthetic air using spark-plug gaps of 0.2–1 mm [15]. Breakdown probability depended on pulse duration and overvoltage, and the estimates of statistical and formative time lags could be of comparable magnitude. In ten-pulse tests at 10 kHz, subsequent breakdowns occurred at a lower voltage after a first breakdown. This is evidence for conditioning by a previous breakdown in that system. Using those subsequent events to set a first-breakdown clearance criterion would mix two different initial states of the gap.

At a nominal amplitude of 40 kV, a single 10 ns pulse reliably broke down a 1 mm air gap, while a train of 1,000 pulses at 100 kHz produced breakdown across gaps as long as 90 mm [16]. This comparison shows that repeated pulses can promote breakdown across substantially longer gaps at the same nominal voltage. Before the first breakdown in the 90 mm gap, streamers from both electrodes nearly bridged the gap. The authors associated the subsequent breakdown with residual plasma channels from those preceding pulses. At the same nominal pulse amplitude of 40 kV, repeated pulses enabled breakdown across substantially longer gaps than a single pulse [16].

Repetitive spark breakdown was studied in a 6 mm atmospheric air gap between 30 mm diameter brass hemispherical electrodes using nominal 40 kV pulses with 5 ns rise time and 10 ns pulse width at 1–100 kHz [17]. Every pulse after the first breakdown caused another breakdown. At 20–100 kHz, the breakdown voltage exhibited millisecond-scale cycles of gradual increase and abrupt decrease, accompanied by an outward shift of the spark channel and its return to the axis. The maximum reached 31.7 kV at 20 kHz, compared with approximately 11 kV at 10 kHz. Schlieren imaging and flow simulations supported an explanation based on the motion of heated, low-density gas left by earlier sparks. These measurements show how repeated sparks can change the gas state over a pulse train. The reported voltages describe successive spark events after first breakdown in this atmospheric-pressure geometry [17].

## IV. Pressure and Discharge Endpoints

Breakdown voltage and time to breakdown were measured under individual submicrosecond impulses of both polarities in a 100 μm needle–plane gap with a needle tip radius of 80 μm [18]. The pressure series covered 6.5–405 kPa, with 20 breakdown events for each gas, pressure, and polarity. For air, the data provide direct evidence of pressure-dependent transient breakdown, including below atmospheric pressure. Breakdown occurred on the rising edge, and charging voltage was adjusted as pressure changed. The reported voltage–time curves therefore characterize that impulse protocol. Applying the same fits to a long square-wave dwell or to a burst would require validation under those waveforms.

Corona inception and complete air-gap breakdown were investigated in 1–5 cm needle–plane gaps under 60 Hz AC and negative DC excitation in an aviation study spanning 10–101 kPa [19-23]. The AC/DC measurements are useful as baselines for assessing what changes when fast repetitive excitation is applied. For the tested needle–plane geometry, the empirical fits for complete breakdown under negative DC and 60 Hz AC are given by [23]

$$V_{BD,DC} = 2.4079 + 0.0252p - 2.1170d + 0.1793pd \quad (1)$$

$$V_{BD,AC} = -0.2088 + 0.0262p + 0.4594d + 0.0778pd \quad (2)$$

where $p$ is the absolute air pressure in kPa, $d$ is the gap length in cm, and both breakdown voltages are in kV. The fits apply within the tested pressure and gap ranges for this electrode configuration. The uniform-field sparkover relation in Section I [1] overestimates the measured breakdown voltages for the needle–plane geometry tested in [23]. For example, at 30 kPa and a gap length of 3 cm, the uniform-field relation gives approximately 28.3 kV, compared with measured values of 12.0 kV under negative DC and 8.9 kV under 60 Hz AC [23]. The higher uniform-field estimate illustrates the importance of field enhancement near the needle tip. The empirical fits therefore provide a geometry-specific basis for estimating breakdown voltage over the tested pressure and gap ranges. Their applicability to fast repetitive pulses requires separate validation. Positive streamers were imaged in room-temperature air at pressures of 1.3–100 kPa using a tungsten needle anode with an approximately 15 μm tip radius facing a plane cathode. Gap lengths ranged from 1 to 16 cm. In a fixed-voltage comparison across a 4 cm gap, streamers propagated farther at 10 kPa than at 100 kPa under the same 10 kV positive impulse. A separate test at 10 kPa used 5 kV positive impulses repeated at 1 Hz [24]. The reported minimum streamer diameter followed $pd_{min} = 0.20 \pm 0.02 \text{ mm} \cdot \text{bar}$, giving $d_{min} \approx 0.2 \ mm$ at 100 kPa and $2.0 \ mm$ at 10 kPa. Here, $d_{min}$ is the streamer diameter. The length in Paschen’s pressure–distance product is the electrode separation. A wider streamer alone does not establish a higher charged-particle density or a greater probability of breakdown. However, the paper provides no complete-gap breakdown voltage or probability at the target cruise pressure of 18.8 kPa under fast, repetitive converter switching waveforms.

A preceding streamer discharge can influence the development of a subsequent discharge through residual ionization [25]. This effect was investigated in artificial air at 13.3 kPa across a 103 mm point–plane gap using two positive, approximately rectangular voltage pulses, each with an amplitude of 13.6 kV and a duration of 200 ns [26]. The waiting time from the end of the first pulse to the start of the second ranged from 400 ns to 10 ms for the cases considered here. For waiting times below about 700 ns, streamers during the second pulse extended channels formed during the first pulse, a behavior termed *direct continuation*. At intermediate delays, the first discharge still influenced the paths of newly initiated streamers. By about 10 ms, the second discharge showed no observable spatial correlation with the first [27].

In a separate pressure series with 200 ns pulses and a fixed ratio of peak voltage to pressure, the maximum waiting time for direct continuation increased as pressure decreased. It varied approximately linearly with $1/p^2$, with a nonzero intercept. A plasma-chemistry model associated direct continuation with an estimated residual free-electron density of approximately $5 \times 10^{11}\ \mathrm{cm}^{-3}$ under the tested conditions [28]. If the same start-to-start spacing were maintained in a periodic pulse train, waiting times of 400 ns to 10 ms would correspond to equivalent pulse repetition frequencies of approximately 100 Hz to 1.67 MHz, calculated as $f_{eq} = 1/(200\ ns + \Delta t)$. This range provides a basis for selecting frequencies when extending the experiment to repetitive square-wave voltage pulses beyond two pulses, with the high-voltage dwell and waiting time specified separately. The double-pulse results show how successive fast pulses can affect the early stages of streamer propagation in reduced-pressure air. Whether streamer memory accumulates over a sustained pulse train and alters complete air-gap breakdown at the target cruise pressure of 18.8 kPa remains to be determined. Point–plane air-gap breakdown was investigated from 13 to 300 kPa using single nanosecond impulses of both polarities with subnanosecond rise times [27]. Voltage, discharge current, and light emission near the pointed electrode were recorded to compare prebreakdown development by polarity. Cumulative discharge evolution was observed in a 2 mm parallel-plate air gap with a 1 mm alumina barrier on the energized electrode [28]. The positive pulses had 8–12 ns rise times and 15–25 ns widths at half maximum. At 26.7 kPa and 2.8 kV, significant filament formation began after the tenth pulse at 100 kHz and increased with subsequent pulses, while the reported gas temperature remained near 380 K. The authors associated the evolution with charge accumulation or the persistence of species from earlier discharges. The low-pressure measurements characterize discharge morphology and energy deposition in the barrier configuration. The continuous-excitation breakdown-voltage sweep was performed at atmospheric pressure.

Needle–plane corona was also measured at 33 kPa under bipolar square-wave excitation at 2 and 5 kHz with microsecond-scale edges [29]. In aviation cable models, 50 Hz square waves with 100 ns rise times gave lower partial discharge inception voltages than 50 Hz sinusoidal excitation [30]. The 20–101 kPa pressure sweep in that study used sinusoidal excitation. These measurements address discharge inception and detection, leaving the voltage for complete breakdown of a bare air clearance under sustained fast-rise square-wave excitation near 18.8 kPa unresolved.

## V. Applicability of Prediction Criteria

### *A. Paschen scaling and streamer inception*

At fixed pressure and gap length, needle radius changes the peak field and the extent of the region with net ionization. Streamer inception can be estimated by integrating the effective ionization coefficient (ionization minus attachment) along an avalanche path. The threshold depends on the assumed electron starting position and electrode curvature [25]. Assessing streamer propagation and complete gap breakdown requires additional evidence.

### *B. Time available for complete breakdown*

Voltage–time fits describe complete breakdown for a specified geometry, pressure, and waveform [18]. The time above the inception threshold may be shorter than the combined statistical and formative delay. Longer dwell can allow initiation and gap bridging at the same rise time. For independent, identical pulses at fixed voltage with single-pulse breakdown probability $q$, the probability of first breakdown by pulse $n$ is $1 - (1 - q)^n$ . At each interpulse interval, compare the measured distribution of the number of pulses to first breakdown with the distribution predicted for independent pulses. A systematic deviation that changes with the interpulse interval would suggest that earlier pulses influence subsequent breakdown. Voltage ramps and post-breakdown conditioning violate its assumptions.

## VI. Research Gaps and Priorities for Aircraft Clearance Design

Aircraft clearance design requires breakdown data for strongly nonuniform electric fields at absolute air pressures from approximately 100 kPa down to 18.8 kPa, under repetitive, high-slew-rate bipolar square-wave voltages at frequencies from tens to hundreds of kilohertz. The published studies reviewed here provide no complete-breakdown measurements that combine these conditions across millimeter- to centimeter-scale gaps. The square-wave breakdown measurements in [7] were limited to a 0.5 mm gap at atmospheric pressure, and the reduced-pressure measurements in [19-23] used negative DC and 60 Hz AC. Other studies measured breakdown at reduced pressure under single impulses [18], [27], examined streamer development under two closely spaced pulses [26], or measured corona under bipolar square-wave excitation [29]. Together, these studies provide useful benchmarks for individual conditions. Complete breakdown under sustained, fast-rise bipolar square waves in strongly nonuniform air gaps near 18.8 kPa remains uncharacterized.

To the best of our knowledge, no published model predicts complete gap breakdown under the combined conditions relevant to these aircraft clearances. The experimental and modeling gaps therefore concern the voltage at which the first conducting channel bridges the gap and how that voltage depends on pressure, electrode geometry, waveform, and pulse exposure.

A controlled experimental program could begin by reproducing the atmospheric needle–plane square-wave measurements and then extending them to millimeter- and centimeter-scale gaps, with intermediate pressure points and measurements at 18.8 kPa. Each geometry would be defined by the tip radius, overall electrode profile, and minimum separation. Measurements of the voltage across the gap would document the positive and negative peaks, overshoot, edge slew rates, and dwell times. Matched tests would vary rise time at fixed repetition rate and vary the interval between pulses at fixed pulse shape and dwell where feasible. Single-pulse and finite-train tests would provide comparisons for sustained converter-representative excitation.

Repeated tests from a recovered gap would establish the distribution of pulse count and elapsed time to first complete breakdown at each voltage. Synchronized voltage and current measurements, supplemented by imaging where feasible, would distinguish corona and streamer propagation from complete gap bridging. Trials that withstand the full exposure would be included in estimating breakdown probability, and the breakdown voltage would be reported for a specified probability and pulse exposure, with uncertainty. Comparing first-breakdown statistics with the independent-pulse prediction in Section V.B across several interpulse intervals would help quantify the influence of earlier pulses. Subsequent sparks would be analyzed separately because a prior breakdown changes the initial state of the gap.

Model development would build on the measured sequence from inception to complete gap bridging. Where heating contributes to the streamer-to-spark transition, plasma transport would be coupled to gas-energy and density evolution. Model predictions would first be checked against time-resolved diagnostics and then against first-breakdown data at conditions outside the calibration set. Tests on representative terminal, connector, and converter clearances under measured switching waveforms would establish whether the resulting relationships transfer from needle–plane benchmarks to practical electrode geometries.

## VII. Conclusion

The reviewed studies show that breakdown-voltage trends depend on electrode geometry and waveform. In the atmospheric bipolar square-wave tests, the direction of the frequency effect varied with rise time. Under short repetitive pulses, increasing the repetition rate could shorten the elapsed time to first breakdown even when more pulses were required. These observations make pulse count and elapsed time complementary measures. At reduced pressure, the DC and 60 Hz AC regressions and the single-impulse voltage–time curves provide baselines for the tested geometries and waveforms. Streamer and corona studies help explain earlier stages of discharge development and possible pulse-to-pulse memory. The unresolved design question is the voltage at which complete breakdown first occurs in strongly nonuniform, millimeter- to centimeter-scale air gaps under fast-rise bipolar square waves at tens to hundreds of kilohertz as pressure falls from approximately 100 to 18.8 kPa. Measurements at fixed voltage should quantify first-breakdown probability over a specified pulse exposure while varying rise time, dwell, and interpulse interval. These data would support model validation from inception through gap bridging and help establish which relationships can be transferred to representative aircraft clearances.

## References

[1] R. Arora and W. Mosch, *High Voltage and Electrical Insulation Engineering*. Hoboken, NJ, USA: Wiley-IEEE Press, 2011, p. 105.

[2] J. Jiang et al., “A review on insulation challenges towards electrification of aircraft,” *High Voltage*, vol. 8, no. 2, pp. 209–230, 2023.

[3] A. Saha and M. Ghassemi, “A review of electrical insulation challenges for electrical powertrain components in the future more- and all-electric aircraft under low-pressure conditions,” *IEEE J. Emerg. Sel. Topics Power Electron.*, vol. 13, no. 4, pp. 4521-4536, Aug. 2025.

[4] A. Iqbal et al., “Influence of discharge polarity on streamer breakdown criterion of ambient air in a non-uniform electric field,” *J. Phys. D: Appl. Phys.*, vol. 56, no. 3, Art. no. 035204, 2023.

[5] M. Hamidieh and M. Ghassemi, “Theory and finite-element simulation methodology of gas discharge plasmas,” *IEEE Access*, vol. 12, pp. 104688-104707, 2024.

[6] M. Hamidieh and M. Ghassemi, “Impact of cathode geometry on negative corona discharge and Trichel pulse characteristics: A comparative analysis of hyperbolic, elliptic, and tangent-circular needle shapes,” *IEEE Trans. Plasma Sci.*, vol. 52, no. 4, pp. 1442-1451, April 2024.

[7] M. Hamidieh and M. Ghassemi, “Conic cross-sectional electrodes and their influence on negative corona discharge and Trichel pulse characteristics,” *IEEE Trans. Dielectr. Electr. Insul.*, vol. 31, no. 4, pp. 2064-2073, Aug. 2024.

[8] B. Adhikari, E. Arafat, and M. Ghassemi, “Impact of frequency and rise time on breakdown voltage of air in needle-to-plane geometry under square wave voltage pulses,” in *Proc. IEEE Dallas Circuits Syst. Conf. (DCAS)*, 2025.

[9] F. Muller, “Der elektrische Durchschlag von Luft bei Ser hohen Frequenzen,” *Archiv fur Elektrotechnik*, vol. 28, no. 6, pp. 341–348, 1934.

[10] T. Luo, M. Ghaffarian Niasar, and P. Vaessen, “Experimental study of air discharge under various frequency stress with inhomogeneous field,” in *Proc. Int. Symp. High Voltage Eng. (ISH)*, 2023, pp. 1162–1166.

[11] T. Shao et al., “An experimental investigation of repetitive nanosecond-pulse breakdown in air,” *J. Phys. D: Appl. Phys.*, vol. 39, no. 10, pp. 2192–2197, 2006.

[12] T. Shao et al., “Experimental study of polarity dependence in repetitive nanosecond-pulse breakdown,” *Chinese Phys.*, vol. 16, no. 3, pp. 778–783, 2007.

[13] T. Shao, G. Sun, P. Yan, and S. Zhang, “Repetitive nanosecond-pulse breakdown in tip–plane gaps of air,” *IEEE Trans. Plasma Sci.*, vol. 34, no. 5, pp. 1620–1625, 2006.

[14] C. Zhang et al., “Pulse repetition frequency effect on nanosecond-pulse diffuse discharge in atmospheric-pressure air with a point-to-plane gap,” *IEEE Trans. Plasma Sci.*, vol. 39, no. 11, pp. 2070–2071, 2011.

[15] M. Balmelli et al., “Experimental analysis of breakdown with nanosecond pulses for spark-ignition engines,” *IEEE Access*, vol. 9, pp. 100050–100062, 2021.

[16] Y. Li et al., “Breakdown, discharge modes, and gaseous recovery of atmospheric air with repetitive 10 ns pulses,” *Phys. Plasmas*, vol. 28, no. 7, Art. no. 073510, 2021.

[17] H. Guan, L. Hong, L. Zhang, Z. Liu, and X. Zou, “Breakdown voltage fluctuation and channel shift under high-repetition-frequency pulses in a gas gap,” *Appl. Phys. Lett.*, vol. 128, no. 1, Art. no. 014101, 2026.

[18] T. Liu et al., “The nanosecond impulsive breakdown characteristics of air, $N_2$ and $CO_2$ in a sub-mm gap,” *Plasma*, vol. 5, no. 1, pp. 12–29, 2022.

[19] M. Hamidieh, S. P. Kalakonda and M. Ghassemi, “Influence of aircraft-environment pressure range on negative DC partial discharge inception voltage,” in *Proc. IEEE Texas Power and Energy Conf. (TPEC)*, College Station, TX, USA, 2024, pp. 1-6.

[20] S. P. Kalakonda, M. Hamidieh and M. Ghassemi, “Corona inception and breakdown in high-altitude, low-pressure air under negative DC voltage for aircraft electrification applications,” in *Proc. IEEE Conf. on Electrical Insulation and Dielectric Phenomena (CEIDP)*, Auburn, AL, USA, 2024, pp. 1-4.

[21] A. Bhojwani, S. P. Kalakonda, M. Hamidieh, and M. Ghassemi, “Behavior of air insulation at sub-atmospheric pressures under negative DC voltages,” in *Proc. IEEE International Power Modulator and High Voltage Conf. (IPMHVC)*, Indianapolis, IN, USA, 2024, pp. 1-4.

[22] S. P. Kalakonda, M. Hamidieh, A. Bhojwani, and M. Ghassemi, “ Negative medium-voltage direct current discharges in air under simulated sub-atmospheric pressures for all-electric aircraft,” *Aerospace*, vol. 11, no. 6, Art. no. 444, 2024.

[23] S. P. Kalakonda, M. A. Khan, and M. Ghassemi, “Corona discharge inception and breakdown voltage: A comparative study for AC and DC voltages in aviation environment,” *IEEE Trans. Plasma Sci.*, vol. 54, no. 3, pp. 1136–1143, 2026.

[24] T. M. P. Briels, E. M. van Veldhuizen, and U. Ebert, “Positive streamers in air and nitrogen of varying density: Experiments on similarity laws,” *J. Phys. D: Appl. Phys.*, vol. 41, no. 23, Art. no. 234008, 2008.

[25] S. Nijdam, J. Teunissen, and U. Ebert, “The physics of streamer discharge phenomena,” *Plasma Sources Sci. Technol.*, vol. 29, no. 10, Art. no. 103001, 2020.

[26] S. Nijdam, E. Takahashi, A. H. Markosyan, and U. Ebert, “Investigation of positive streamers by double-pulse experiments, effects of repetition rate and gas mixture,” *Plasma Sources Sci. Technol.*, vol. 23, no. 2, Art. no. 025008, 2014.

[27] D. V. Beloplotov, V. F. Tarasenko, M. I. Lomaev, and D. A. Sorokin, “Inverted polarity effect at the subnanosecond high-voltage breakdown of air,” *IEEE Trans. Plasma Sci.*, vol. 43, no. 11, pp. 3808–3814, 2015.

[28] Mahreen, D. Xu, D. Shaw, and P. Bruggeman, “Breakdown and discharge characteristics of high repetition frequency nanosecond pulsed air dielectric barrier discharge,” *High Voltage*, vol. 11, pp. 445–457, 2026.

[29] A. Nasr Esfahani, S. Shahabi, and B. Kordi, “Partial discharge detection and identification at low air pressure in noisy environment,” *High Voltage*, vol. 6, no. 5, pp. 850–860, 2021.

[30] R. Wen, P. Wang, S. Liu, D. Zhao, and L. Zhou, “Effect of voltage parameters on partial discharge inception voltage of aviation cables under low-pressure conditions,” *Insulating Materials*, vol. 59, no. 4, pp. 62–70, 2026.